\documentclass{aa}
\usepackage{graphicx}
\usepackage{txfonts}
\usepackage{gensymb}
\usepackage{amsmath}
\usepackage{placeins}
\usepackage{hyperref}
\hypersetup{colorlinks,linkcolor={black},citecolor={blue},urlcolor={blue}}
\graphicspath{{./}}

\providecommand{\ion}{}\renewcommand{\ion}[2]{#1\,\textsc{\romannumeral #2}}   
\newcommand{\nodata}{\ldots}
\newcommand{\facilities}[1]{\medskip\noindent\textit{Facilities:} #1\par}
\newcommand{\software}[1]{\noindent\textit{Software:} #1\par}

\begin{document}

\title{An Apparent 27$'$ Diameter Planetary Nebula with a 14$'$ Long Emission Trail}

\author{Yann Sainty\inst{1}
        \and Julien De Winter\inst{2}
        \and Justin Anderson\inst{3}
        \and Robert A.\ Fesen\inst{4} }

\institute{Sainty Astronomy, 67370 Berstett, France\\
           \email{contact@yann-sainty.com}
           \and University of Mons, 20 Place du Parc, B-7000 Mons, Belgium
            \and MDM Observatory, Kitt Peak National Observatory, 950 N.         Cherry Ave., Tucson, AZ 85719, USA
           \and 6127 Wilder Lab, Department of Physics and Astronomy,
                Dartmouth College, Hanover, NH 03755 USA }

\date{}

\abstract
{We present deep narrowband imaging and an analysis of a large
emission nebula located 9$'$ south of $\gamma$~Aql.}
{We aim to establish the nature of this nebula and to identify its
ionizing source.}
{We obtained 53~hr of H$\alpha$ and [\ion{O}{3}] imaging, examined the
nebula in the Northern Sky Narrowband Survey (NSNS) data, searched
Gaia~DR3 and DR4 for candidate ionizing stars, and obtained Johnson
$UBV$ photometry of the likely central star.}
{The nebula consists of a 
$\sim12'$ diameter [\ion{O}{3}]-dominated nebula
surrounded by a broader, 27$'$ diameter H$\alpha$ envelope, with a fainter, narrow
emission trail extending some 14$'$ north-northeastward.
No catalogued optical nebula exists at this position.
A bright (G = 12.4) solar-color star lies at the geometric center of the
shell. Gaia DR4 astrometry resolves it as a binary with a 1147~d (3.14~yr)
orbital solution,
and the shell's ionization requires a source supplying at least
$5\times10^{45}$ ionizing photons s$^{-1}$, pointing to a hot compact
companion in an Abell~35-like configuration.
At the central star's Gaia DR4 distance of 803~pc, the nebula is
$\sim$6.3~pc across, an order of magnitude larger than Abell~35,
a difference we attribute to the object being close to ionization-bounded
whereas Abell~35 is matter-bounded.
$UBV$ photometry of this star shows an ultraviolet excess of
0.2--0.3~mag ($U-B = -0.05 \pm 0.10$), consistent with such a
companion.}
{The nebula appears to be a highly evolved PN ionized by a hot compact
companion of the central star, as in Abell~35, although ambient gas
photoionized by this companion cannot yet be excluded. Its trail,
similar to that of HFG~1, may be related to the star's supersonic
motion through the ISM, although its direction does not support a
simple wake. Spectroscopy of the nebula, the trail, and the
central star is needed to confirm this picture.}


\maketitle

\section{Introduction}

Highly evolved planetary nebulae (PNe) and their mimics form an
observationally challenging class of objects. They are angularly large, of very low
surface brightness, and often strongly shaped by their interaction with the
interstellar medium (ISM) \citep{Tweedy1996, Frew2010}.
Common-envelope interaction is now observationally linked to the
ejection and shaping of PNe \citep{BondLivio1990, DeMarco2008,
Hillwig2016}. However, detecting the hot ionizing components in these
systems can be difficult when the cool companion outshines them.

The archetype of this binary configuration is Abell~35, whose
bright central object is the rapidly rotating cool star BD$-$22$\degree$3467
paired with a hot DAO white dwarf companion
($T_{\rm eff} = 80\pm3$~kK; \citealt{Jacoby1981, Herald2002}).
The pair separation is relatively wide. Its Gaia astrometric orbit has
a period of 790~d \citep{Bhattacharjee2026} and no short-period radial
velocity variations are seen \citep{Gatti1997}, while the cool star's spots
and chromospheric activity betray spin-up by past interaction
\citep{Jasniewicz1992}, a signature also traced by X-ray emission in
similar systems \citep{Montez2010}. The nebula itself is now generally
regarded as photoionized local ISM shaped by the system's supersonic
motion, with a pronounced bow-shock morphology \citep{Hollis1996,
Frew2010}.

Another instructive case is HFG~1, a $\sim$10$'$ planetary nebula
discovered by \citet{Heckathorn1982} around what proved to be the
pre-cataclysmic binary V664~Cas, which consists of a hot sdO/pre-white dwarf primary
($T_{\rm eff} \approx 50$--60~kK based on IUE spectra;
\citealt{HeckathornFesen1985}) with a more massive cool companion in a
0.58~d orbit showing strong reflection effects
\citep{Bond1989, AckerStenholm1990, Shimanskii2004}.
Deep wide-field imaging later revealed a spectacular emission trail at
least 20$'$ long behind the system, interpreted as a
$\sim$$10^{5}$~yr record of its supersonic passage (29--59 km
s$^{-1}$) through the local ISM \citep{Boumis2009}.
A comparable phenomenon is present around the AGB star Mira, whose
2$\degree$-long ultraviolet tail traces $\sim$450,000~yr of mass loss
swept downstream by the star's motion \citep{WareingMira2007}.

On larger physical scales, hot white dwarfs and pre-white dwarfs moving through
the ISM can ionize parsec-scale volumes of ambient gas, as demonstrated
by the degrees-wide ionized nebulosity associated with PG~1034+001
\citep{Hewett2003, Rauch2004}.
Distinguishing a genuine, highly evolved PN from such photoionized
ambient gas, one of several kinds of ``PN mimics'' \citep{Frew2010},
generally requires a combination of morphology, the
identification of the ionizing star, and stellar kinematics.

\begin{figure*}[t]
\centerline{\includegraphics[angle=0,width=15.5cm]{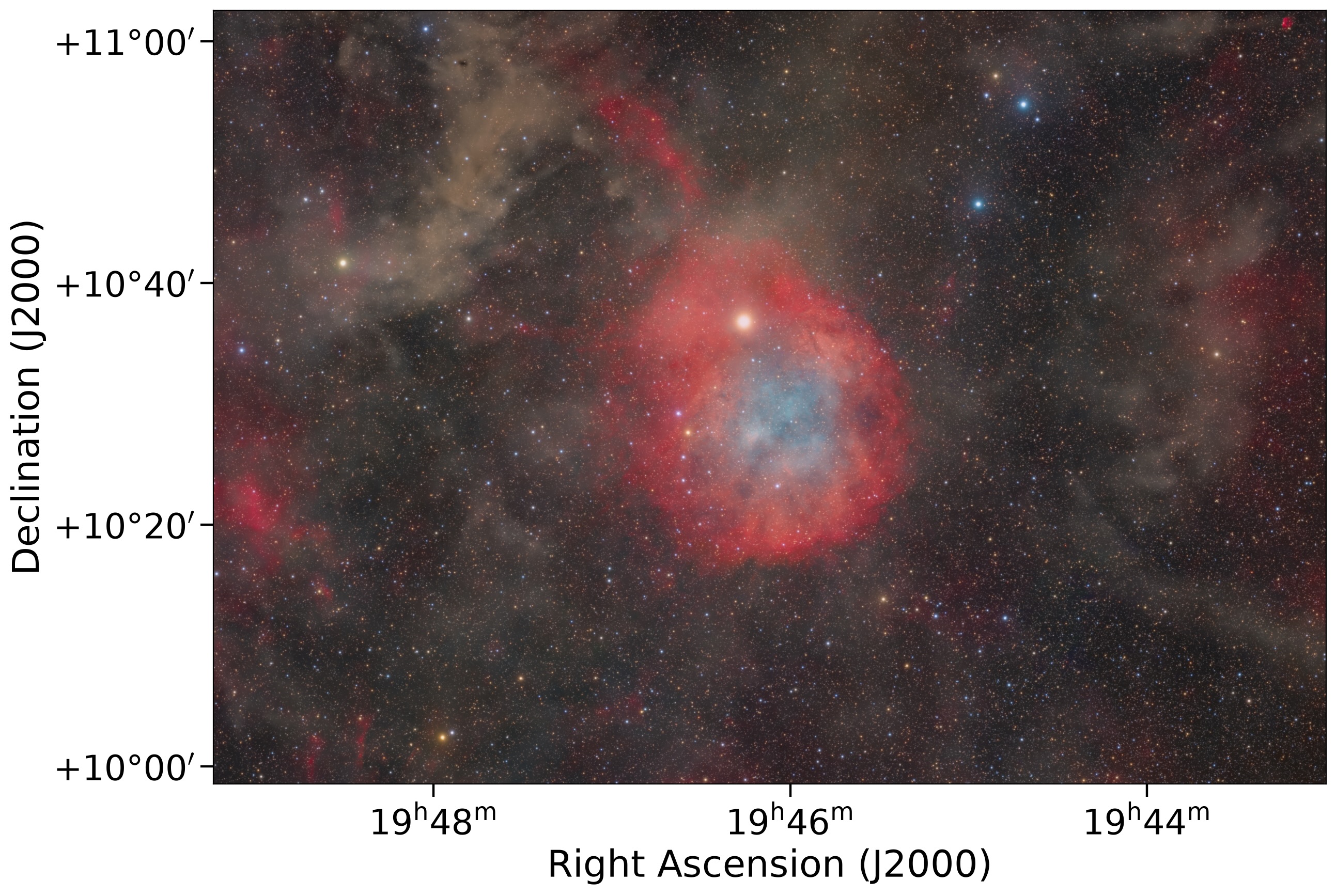}}
\caption{Color composite: H$\alpha$ (red),
[\ion{O}{3}] (blue) and broadband L,R,G,B images. The bright star in the nebula's
northern part is $\gamma$~Aql, whose halo, together with dust,
adds to the brightness of this region.
\label{FigWide}}
\end{figure*}

During an inspection of [\ion{O}{3}] images from the Northern Sky
Narrowband Survey (NSNS; \citealt{Ziegenbalg2025})
we noticed a faint, uncatalogued patch of diffuse emission
in Aquila adjacent to the bright star
$\gamma$~Aql (Tarazed). We subsequently obtained deep H$\alpha$ and [\ion{O}{3}] images which
revealed a large shell-like emission nebula
(Fig.~\ref{FigWide}). The nature of the nebula has been briefly discussed by
\citet{Ziegenbalg2023} on the basis of high-resolution H$\alpha$ images obtained with a 40~cm telescope. It is not listed 
in PN, supernova remnant (SNR), or emission nebula catalogs. The nearest entry in the HASH PN database \citep{Parker2016} lies 73$'$
away, and SIMBAD lists no emission-type nebular object within
30$'$. We have designated this nebula as ZieSaiDW~2
following the discoverer-initials naming convention of the registry
of amateur planetary nebula discoveries \citep{LeDu2022}.\footnote{The authors informally call this object the ``Pirate the Cat Nebula'' after the first author's cat, Pirate.}

Here we report our deep narrow passband imaging observations of this nebula, an analysis of the potential candidate ionizing stars, and follow-up UBV imaging.
Our observations are described in \S2, with results and
discussion presented in \S3.

\section{Observations}

\subsection{Deep Narrowband Imaging}

Deep images of the field were obtained between 2026 August 7
and 24 using an Askar FRA600 f/5.6 apochromatic astrograph (600~mm focal
length) located in Texas, USA, equipped with a ZWO ASI2600MM Pro CMOS
camera ($6248 \times 4176$ pixels of 3.76~$\mu$m), yielding an image
scale of $1\farcs29$~pix$^{-1}$ and a $2.2\degree \times 1.5\degree$
field of view, on a Sky-Watcher EQ6-R Pro mount.
Narrowband images were taken through ZWO 7~nm passband H$\alpha$ and
[\ion{O}{3}] $\lambda$5007 filters, with total exposure times of
18.3~hr ($55 \times 1200$~s) and 34.3~hr ($95 \times 1200$~s and $16 \times 600$~s),
respectively. Broadband L,R,G,B images were also obtained, with total
exposures of 7.2~hr in luminance ($143 \times 180$~s) and 3.5~hr
($70 \times 180$~s) in each of R, G, and B.
These data were reduced and processed using PixInsight and Photoshop.

Processing of this field is complicated by the presence of
$\gamma$~Aql (V = 2.7) only 9$'$ north of the nebula's center and by
Altair (V = 0.8) just outside the field of view, both of which produce
extended halos and gradients that must be carefully separated from the
faint nebular emission.

\subsection{MDM Observatory Imaging}

The bright star at the geometric center of the nebula (Star A, \S3.2)
is a candidate central star. Johnson $UBV$ images of its field were
obtained on 2026 November 11 and 12 (UT) with the MDM Observatory
2.4~m Hiltner telescope at Kitt Peak  
using the Ohio State Multi-Object Spectrograph (OSMOS; \citealt{Martini2011}).
This instrument employs 
a $4096 \times 4096$ CCD for both imaging and spectra.  In imaging mode, this telescope/camera system yields a clear FOV of $18' \times 18'$. On-chip $2 \times 2$  pixel binning gives  
an image scale of
$0\farcs54$~pix$^{-1}$. Seeing was $1''$--$2''$.
Exposures were 10~s and 20~s in $U$, $2\times20$~s in $B$, and 10~s
in $V$. The frames were bias-subtracted, flat-fielded, cropped, and
cleaned of cosmic rays using 
L.A. Cosmic software \citep{vanDokkum01}.
The $U$-band calibration is tied to Landolt standard stars in SA~110
and SA~111 \citep{Landolt1992} observed on the same night, while the
$B$ and $V$ zero points were derived directly in the target field
from Gaia DR3 synthetic photometry standards
\citep[GSPC;][]{Montegriffo2023}, which are themselves standardized
on the Landolt system. Where the two routes can be compared, they
agree to better than 0.04~mag.

\subsection{Survey and Archival Data}

The nebula was first noticed in the Northern Sky Narrowband
Survey (NSNS) data and reported by \citet{Ziegenbalg2023}. We also examined
the NSNS DR0.2 [\ion{O}{3}], H$\alpha$, [\ion{S}{2}] and continuum
images \citep{Ziegenbalg2025}.
No radio counterpart is present in NVSS \citep{Condon1998}, and WISE 22~$\mu$m shows no
significant counterpart, both arguing against a supernova remnant
interpretation, as does the nebula's regular morphology.
Surface photometry of the shell was performed on the calibrated
composite H$\alpha$ map of \citet{Finkbeiner2003}.
For the analysis of potential ionizing stellar sources, 
we have made use of the white dwarf catalog of
\citet{GentileFusillo2021}, the hot subdwarf catalog of
\citet{Culpan2022}, and the geometric distance estimates of
\citet{BailerJones2021}.
Where available, we have also adopted the improved astrometry of Gaia~DR4
\citep{GaiaDR4}, including its non-single-star solutions.
The properties described below, an [\ion{O}{3}]-dominated inner nebula with a
candidate ionizing star at its geometric center, lead us to regard the
object as a previously unidentified, evolved planetary nebula. The
alternative of a photoionized nebula is discussed in \S3.5.

\section{Results and Discussion}

\subsection{The Nebula}

\begin{figure*}[t]
\centerline{\includegraphics[angle=0,width=17.0cm]{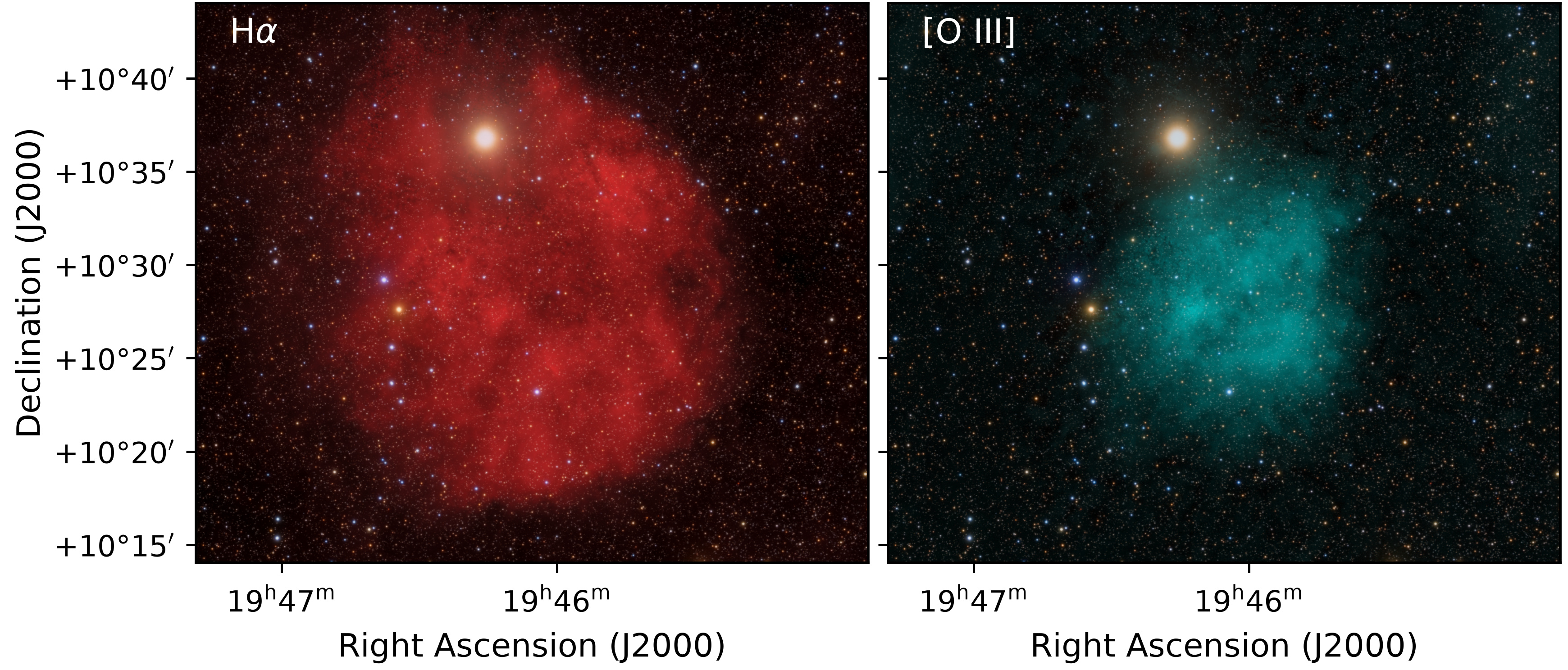}}
\caption{Continuum-subtracted H$\alpha$ (left, red) and [\ion{O}{3}] (right, teal) close-up
images of the nebula shown as color positives, illustrating the internal
structure of the H$\alpha$ envelope and of the [\ion{O}{3}]-dominated
shell inside it. The stars were added back for reference.
Each panel is 36$'$ $\times$ 30$'$.
North is up, east to the left.
\label{FigNeg}}
\end{figure*}

\begin{figure}[t]
\centering
\includegraphics[angle=0,width=8.8cm]{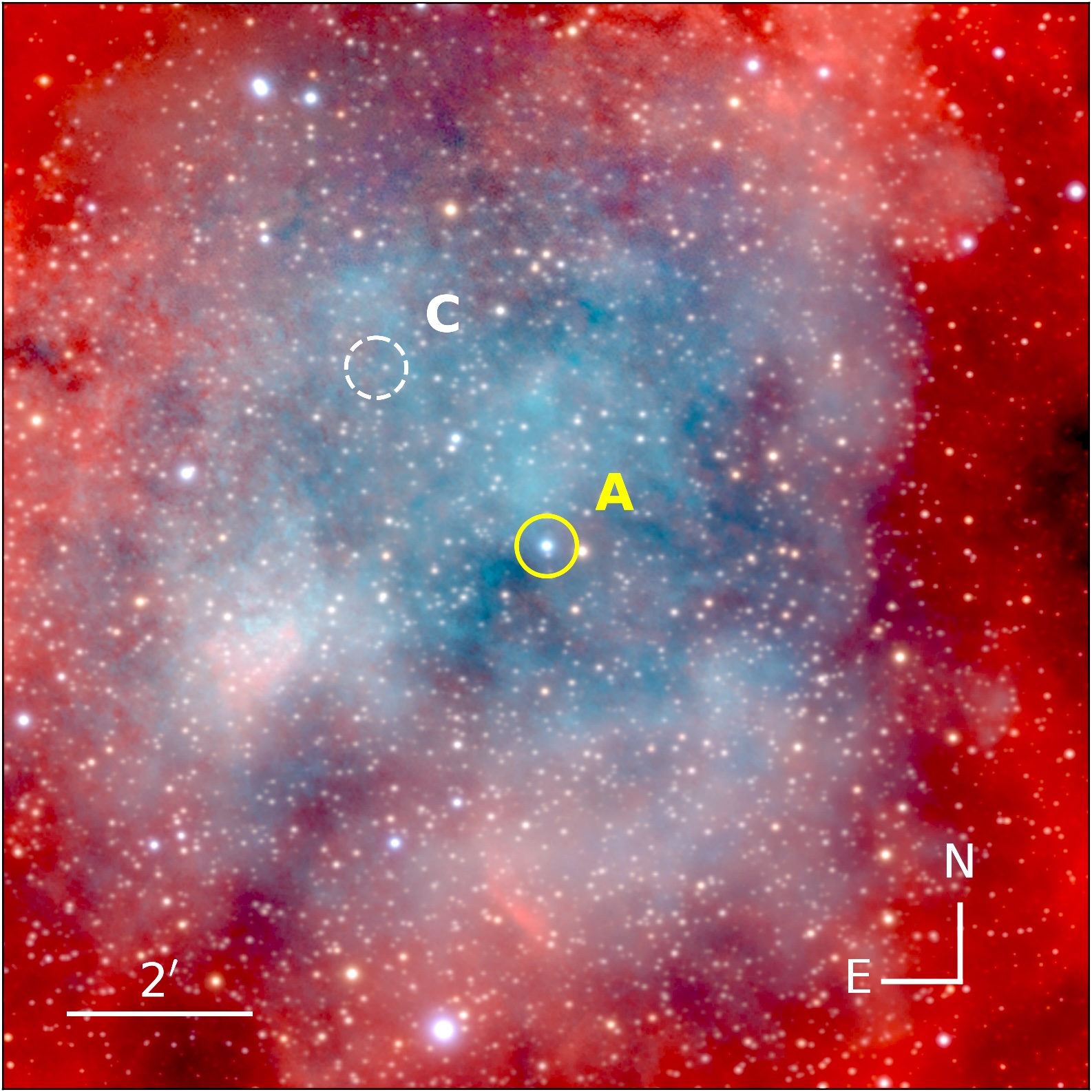}
\caption{Central 12$'$ of the shell (color composite), with the
central star, Star A, and the faint blue candidate, Star C, marked.
\label{FigChart}}
\end{figure}

Our deep H$\alpha$ and [\ion{O}{3}] $\lambda$5007 images reveal a fairly round,
[\ion{O}{3}]-dominated nebula of roughly 12$'$--14$'$ diameter centered at
$\alpha$(J2000) = 19$^{\rm h}$45$^{\rm m}$59.7$^{\rm s}$,
$\delta$(J2000) = +10$\degree$28$'$32$''$
($l = 48.57\degree$, $b = -7.09\degree$),
surrounded by a broader, 27$'$ diameter H$\alpha$ envelope.
In azimuthally averaged profiles, the [\ion{O}{3}] emission peaks at the
center and falls to half its central value at a radius of $\sim$7$'$,
whereas the H$\alpha$ surface brightness stays nearly flat out to a
radius of $\sim$10$'$ and drops steeply between 11$'$ and 14$'$.
Figure~\ref{FigNeg} compares the nebula's appearance in these two
emission lines, and Figure~\ref{FigChart} shows the central region of
the shell in color.
The shell shows considerable internal structure in both emission line images.
The H$\alpha$ emission extends north of $\gamma$~Aql, where it is fainter
than in the rest of the nebula. Signal is also present there in the NSNS
data. This region is affected by the star's halo and broadband images
record this halo as well as dust, which make the northern part of the
nebula look brighter in Figure~\ref{FigWide} than in H$\alpha$ alone.

\subsection{Candidate Ionizing Stars}

The [\ion{O}{3}]-dominated character of the shell requires an ionizing
source with $T_{\rm eff} \gtrsim 60,000$~K, yet no such star is
catalogued coincident with the nebula. We therefore searched Gaia~DR3 
within 8$'$ of the nebula's center, together with the white dwarf \citep{GentileFusillo2021} and hot subdwarf \citep{Culpan2022} catalogs.

The outstanding candidate is Gaia DR3 4302050899661951232 (hereafter
Star A), a bright (G = 12.43) star located at the geometric center of the shell,
with a parallax of $1.2449 \pm 0.0089$~mas in Gaia~DR4
($d = 803\pm19$~pc).
Its solar-like color (BP$-$RP = +0.78) rules it out as the ionizing
source itself, but its elevated Gaia~DR3 RUWE of 1.71 suggests an unresolved
companion, and Gaia~DR4 confirms this directly. The star carries an
astrometric orbital solution with $P = 1147.5 \pm 6.4$~d (3.14~yr),
$e = 0.20 \pm 0.03$, and a photocenter semi-major axis of
$0.440 \pm 0.011$~mas (0.35~au at 803~pc), while the accompanying
DR4 mass analysis assigns the primary 1.0--1.3~M$_{\odot}$ and only
weakly constrains the companion mass (0.2--1.8~M$_{\odot}$).

This configuration is similar to the Galactic nebula, Abell~35, in which a hot compact
companion provides the ionizing photons while the cool star dominates
the optical light.
Given the near-perfect centering of this star within the nearly
spherical shell (see Fig.~3), we regard two other ionizing sources as
unlikely. These are Star B (Gaia DR3 4302003998622347776), a hot
($T_{\rm eff} \approx 38{,}000$~K) white dwarf at 345~pc and lying
$\sim$5$'$ outside the H$\alpha$ envelope, and Star C (Gaia DR3 4302051075776226560), a
faint (G = 20.9)  blue source some 2.7$'$ northeast of center
for which Gaia~DR4 measures a proper motion ($\mu \approx
11.5$~mas~yr$^{-1}$, dominated by $\mu_{\delta} = -11.4 \pm
0.6$~mas~yr$^{-1}$) but still no significant parallax.
All other blue Gaia sources within 8$'$ are luminous normal stars, and
GALEX does not cover the field.
The bright star $\gamma$~Aql cannot be the ionizing source either. It is a
K-type giant, far too cool to ionize the nebula, and the [\ion{O}{3}] emission
peaks near Star A rather than near $\gamma$~Aql.
Stars A and C are marked in Fig.~\ref{FigChart}, with Star B lying outside the field shown.

\begin{figure*}[t]
\centerline{\includegraphics[angle=0,width=17.0cm]{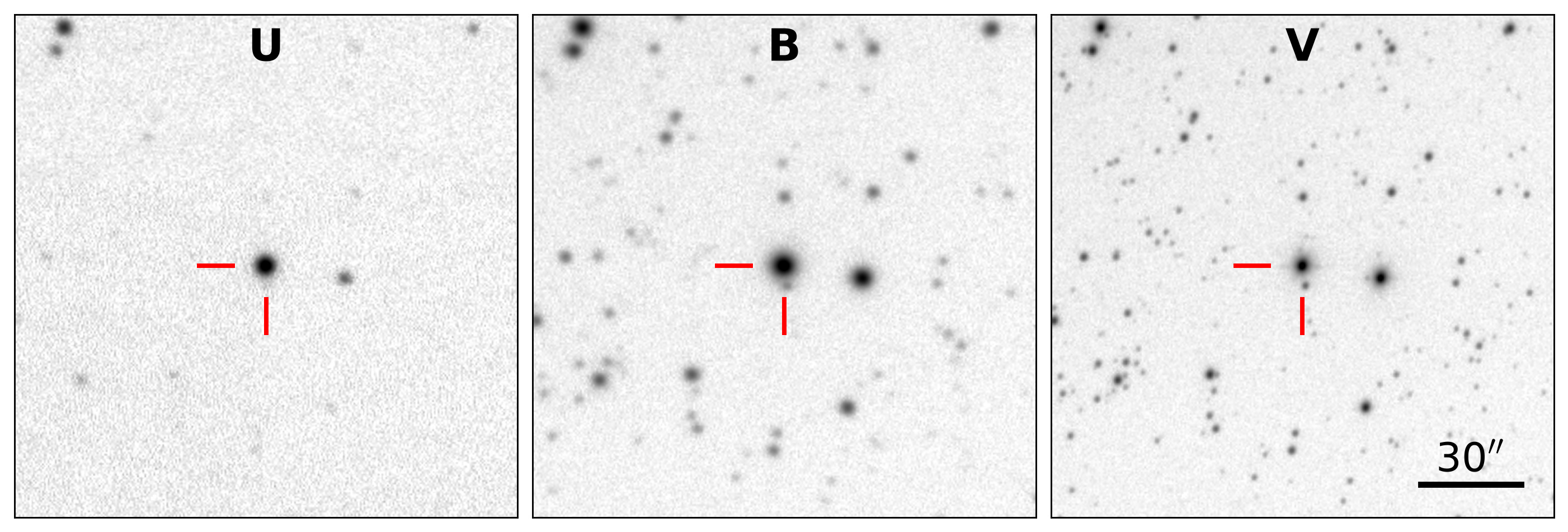}}
\caption{MDM 2.4~m $U$ (left), $B$ (middle), and $V$ (right) images
of the central star, Star A, indicated by the tick marks. Each panel is
$150'' \times 150''$. North is up, east to the left.
\label{FigUBV}}
\end{figure*}

From MDM $UBV$ photometric images
(Fig.~\ref{FigUBV}), we find Star A to have 
 $U = 13.08$, $B = 13.13$, and
$V = 12.55$, giving $U-B = -0.05 \pm 0.10$ and $B-V = +0.58 \pm 0.04$.
For a single reddened solar-color star of this $B-V$ the expected
color would be $U-B \approx +0.15$ to $+0.25$. The measured value is
0.2--0.3~mag bluer, an ultraviolet excess at the 2--3$\sigma$ level
consistent with the hot compact companion inferred from Gaia DR4 data.
The faint blue candidate Star C is only weakly constrained by these
short exposures ($B = 21.0 \pm 0.2$, $U > 19.3$ and $V > 20.8$ at
$3\sigma$).

Table~\ref{TabComp} compares ZieSaiDW~2 with four objects, each sharing
one of its main properties. Abell~35 and Pa~27 have a bright cool star
outshining a hot companion, HFG~1 shows a long emission trail behind a
fast-moving binary, and PG~1034+001 is a hot white dwarf photoionizing
a large volume of ambient gas. Abell~35 is the
prototype of a small class of similar binary nuclei
\citep[see][for a recent list]{Bhattacharjee2026}, of which Pa~27 is a
recently identified member \citep{BondZeimann2024}.
Assuming a binary configuration for Star A, the Abell~35 system provides an interesting 
roadmap for characterizing the ZieSaiDW 2 binary. The 1147~d orbit of Star A is comparable to the 790~d Gaia orbit of
Abell~35 \citep{Bhattacharjee2026}. At $\approx$800~pc, such a binary,
a few au across, would subtend only a few mas and remain
unresolved, consistent with the sub-mas photocenter orbit reported by Gaia~DR4. The cool star should then display the classic signatures of
a spun-up companion, namely photometric rotational modulation and
chromospheric activity \citep{Jasniewicz1992}, coronal X-ray emission
\citep{Montez2010}, and a composite ultraviolet spectrum revealing the
hot component directly \citep{Herald2002}.

\subsection{The Emission Trail}

The most distinctive feature of ZieSaiDW~2 is a narrow
emission trail extending $\approx$14$'$
north-northeastward from the shell's northern rim, with a gentle
curvature (Fig.~\ref{FigWide}).
The feature is confirmed in the NSNS survey data. 

In projection, the trail does not join the shell seamlessly. Its
H$\alpha$ emission becomes very faint and nearly disappears just north of the shell's rim.
In addition, a few shorter,
emission patches lie farther northeast, so a chance
superposition of unrelated filaments cannot be formally excluded.
Nevertheless, two observations favor a physical connection. In our
deep color image (Fig.\ 1) the trail's H$\alpha$ emission appears to continue,
at a very low level, into the shell, and its faintest section
coincides with a foreground dust lane crossing the line of sight,
which may contribute to the apparent fading. 
The nebula's H$\alpha$ emission extends farthest along its northern region, just where it lies closest to the trail.

In the case of the large planetary nebula HFG~1 which shows an extensive trail of H$\alpha$ emission, both its emission bow shock and its long emission trail are
attributed to the high space velocity of its central binary star, V664~Cas.
ZieSaiDW~2's central star candidate is similar in this
respect. The Gaia DR4 orbital solution of Star A (\S3.2) gives a proper
motion of $(\mu_{\alpha*}, \mu_{\delta}) = (-6.31, -3.99)$~mas~yr$^{-1}$,
free of the orbital motion that affects the Gaia DR3 value. Correcting
it for the reflex of Galactic rotation and solar motion
\citep[e.g.,][]{Bond2025}, Star A moves toward position angle (PA)
$\approx$269$\degree$ relative to its local, co-rotating ISM, with a
transverse velocity of $\approx$25~km~s$^{-1}$, essentially identical to the
$\approx$25~km~s$^{-1}$ we derive for V664~Cas with the same method.
Both stars, therefore, move supersonically with respect to ambient
photoionized gas, assuming an ISM sound speed of 12--15~km~s$^{-1}$. The direction of motion is robust to
the adopted Galactic rotation model to within a few degrees. The
predicted anti-motion direction is PA~$\approx$89$\degree$, whereas the
axis of the trail lies at PA~$\approx$38$\degree$, an offset of
$\approx$50$\degree$. Bringing the two into agreement would require
local gas motions of $\approx$20~km~s$^{-1}$ relative to Galactic
rotation, about twice the streaming motions typically assumed. The
trail's direction therefore does not support a simple wake behind the
moving star, although it does not exclude one. Alternatively, the trail
may be a pre-existing interstellar filament photoionized by the same
hot source, in which case its direction need not follow the stellar
motion. The trail's curvature may itself reflect local gas motions.

A simple timescale argument can explain both the existence and the
length of the trail. At the ambient density discussed below in \S3.4
of $n \approx 2$~cm$^{-3}$, the hydrogen recombination time is
$1/(n\,\alpha_B) \approx 6\times10^{4}$~yr, during which the star
travels $\approx$1.5~pc in the plane of the sky, or $\approx$6.5$'$ at
800~pc. Gas ionized during the star's passage should remain visible as
a fading trail of roughly this length behind it. The observed
$\approx$14$'$ ($\approx$3.3~pc) trail is about twice this length,
and both a modest radial velocity component and a lower ambient
density along the trail (which lengthens the recombination time) would
close the remaining gap.

ZieSaiDW 2's trail is also similar to HFG~1's emission trail
\citep{Boumis2009}. Namely similar angular lengths (20$'$ vs.\ 14$'$) and 
similar implied ages ($\sim$$10^{5}$
vs.\ $\sim$$6\times10^{4}$~yr). The comparison extends
to the stellar kinematics where our Gaia-based method yields nearly
identical transverse velocities relative to the local ISM for the two
systems ($\approx$25 km s$^{-1}$ for both). \citet{Boumis2009} estimated 29--59
km s$^{-1}$ for HFG 1's CSPN V664~Cas from pre-Gaia distances. HFG 1's anti-motion direction lies within 15$\degree$--30$\degree$ of
the observed HFG~1 trail position angle of 316$\degree$
\citep{Boumis2009}. For ZieSaiDW~2 the offset is larger, $\approx$50$\degree$. 

If the trail is linked to the star's motion, it can arise in two ways. The trail is
ambient interstellar gas ionized during the star's passage and is now
recombining, as discussed above. A second way suggested by the cases of
HFG~1 and Mira \citep{Boumis2009, WareingMira2007}, the trail
consists of the star's own historical mass loss, swept downstream by
ram pressure as the system ploughs through the ISM, and photoionized
by the hot source. In this situation, the trail is a fossil record of the central star's progenitor's AGB wind. Nebular spectroscopy of the trail yielding density,
kinematics, and  especially a nitrogen abundance estimate which would be expected to be enhanced in ejected
material, may discriminate between the two scenarios.

Either picture may explain why long ionized trails are not commonly
observed around PNe. Such trails are far fainter than the parent
shell and fade within a recombination time. Thus their detection
requires an evolved, extended nebula, supersonic motion relative to
the local gas, and very deep and wide-field imaging --- conditions rarely
met simultaneously \citep{Wareing2007}.

\begin{table*}[t]
\caption{Comparison with related objects.}
\label{TabComp}
\centering
\setlength{\tabcolsep}{10pt}
\begin{tabular}{lccccc}
\hline\hline
Object & Diam. & $d$ & Size & Trail & Central Star \\
 & ($'$) & (pc) & (pc) & & \\
\hline
Abell 35$^{a}$      & $\sim$13 & 163       & $\sim$0.6  & bow shock    & cool + hot WD (80 kK) \\
Pa 27$^{b}$         & 1.2      & 1437      & 0.5        & \nodata     & cool + hot ($\sim$50 kK) \\
HFG 1$^{c}$         & $\sim$10 & $\sim$710 & $\sim$2    & $\geq$20$'$ & cool + hot sdO/pre-WD \\
PG 1034+001$^{d}$   & degrees  & $\sim$155 & several pc & \nodata     & single hot WD \\
ZieSaiDW 2$^{e}$     & 27       & $803\pm19$       & 6.3        & 14$'$        & cool + hot comp.? \\
\hline
\end{tabular}
\par\smallskip
\parbox{0.86\textwidth}{\footnotesize\raggedright
$^{a}$\citet{Jacoby1981}; \citet{Herald2002}; \citet{Hollis1996}.
$^{b}$\citet{BondZeimann2024}, with the distance of \citet{BailerJones2021}.
$^{c}$V664 Cas; \citet{Heckathorn1982}; \citet{Boumis2009}; distance
from the Gaia DR3 parallax of V664 Cas.
$^{d}$\citet{Hewett2003}.
$^{e}$This paper; assuming Star A's distance.}
\end{table*}

\subsection{Ambient Density and the Required Ionizing Luminosity}

To quantify the shell's energetics, we measured its H$\alpha$ surface
brightness on the calibrated composite map of \citet{Finkbeiner2003},
obtaining $8.2$~R above background. This corresponds to an emission
measure of $\approx 23$~cm$^{-6}$~pc and, for a 6.3~pc path at 800~pc,
a mean density $n \approx 1.9$~cm$^{-3}$.
The same measurement performed on Abell~35 yields
$n \approx 10$~cm$^{-3}$.

A density ratio of 5 corresponds to only a factor of $\sim$3 in
Str\"omgren radius ($R_S \propto n^{-2/3}$), so the density difference
alone cannot explain why ZieSaiDW~2 is an order of magnitude
larger than Abell~35 ($\sim$6.3~pc vs.\ $\sim$0.6~pc).
The required supply of ionizing photons, however, tells a consistent
story. The observed H$\alpha$ luminosity of the shell requires the
ionizing source to provide at least $5\times10^{45}$ ionizing photons
s$^{-1}$, a lower limit that follows directly from the luminosity,
independent of geometry, and which extinction corrections can only
raise. Abell~35's bubble requires only $\sim$$10^{44}$ photons
s$^{-1}$, several times less than its $\sim$80,000~K companion
actually supplies. Abell~35 is matter-bounded, its size set by the
local gas supply, whereas ZieSaiDW~2 would be close to
ionization-bounded, its size being a true Str\"omgren radius.

This requirement makes a testable prediction. A standard-size white
dwarf struggles to supply $5\times10^{45}$ photons s$^{-1}$ even at
100,000~K. Indeed, an exact twin of Abell~35's companion
($T_{\rm eff} = 80$~kK, $R = 0.0165$~R$_{\odot}$; \citealt{Herald2002})
would fall short of the requirement by a factor of $\sim$6, so the
hidden companion of Star A should rather be a compact pre-white
dwarf or hot subdwarf, precisely the kind of star found at the heart
of HFG~1.
The ultraviolet excess measured for Star A (\S3.2) is consistent
with this picture. The companion's temperature and radius, and hence
its nature, must await ultraviolet or optical spectroscopy.

\subsection{Summary}

We have presented deep H$\alpha$ and [\ion{O}{3}] imaging of
ZieSaiDW~2, a large emission nebula 9$'$ south of $\gamma$~Aql first
noticed in NSNS survey data. Our main results are:

(1) The nebula consists of a $\sim$12$'$ [\ion{O}{3}]-dominated shell
inside a 27$'$ H$\alpha$ envelope, with a fainter 14$'$ trail
extending north-northeastward. Both the shell and the trail are
recovered in the NSNS data.

(2) The solar-color star at the shell's geometric center, Star A, is a
binary with a 1147~d Gaia~DR4 orbit, at 803~pc. Its $UBV$ colors show
a 0.2--0.3~mag ultraviolet excess, consistent with a hot compact
companion in an Abell~35-like configuration.

(3) The H$\alpha$ luminosity of the shell requires at least
$5\times10^{45}$ ionizing photons s$^{-1}$, more than a standard hot
white dwarf supplies, which points to a pre-white dwarf or hot
subdwarf companion, as in HFG~1.

(4) Star A moves at $\approx$25~km~s$^{-1}$ relative to its local
ISM, like V664~Cas in HFG~1. Its trail is about twice as long as the
distance the star travels in a recombination time, and it lies
$\approx$50$\degree$ from the direction expected for a simple wake.

(5) Whether the nebula is an evolved PN or ambient gas ionized by the
hot companion cannot be decided from imaging alone.

There are two possible interpretations of this nebula. It may be an evolved PN where the WD is the hot companion of the bright central star. For
the 12$'$ [\ion{O}{3}] shell (2.8~pc at 803~pc), expansion velocities
of 15--25~km~s$^{-1}$, typical of evolved PNe, imply a kinematic age
of $\approx$55--90~kyr.

On the other hand, the nebula may be ambient interstellar gas photoionized by
the hot companion, as is now thought for Abell~35, and observed
around PG~1034+001 (\S1). Its large size (6.3~pc), its low mean
density ($n \approx 1.9$~cm$^{-3}$; \S3.4), and its nearly
ionization-bounded character are consistent with this view, in which
the size of the nebula reflects the local gas distribution and the
ionizing luminosity rather than an expansion age.

Nebular spectroscopy may help decide its true nature. An expanding PN shell should show split or broadened
emission lines and an enhanced nitrogen abundance, whereas ionized
ambient gas should be at rest relative to the local ISM, with normal abundances.
Additional spectroscopy of the faint emission trail, and ultraviolet spectroscopy of Star A may prove decisive.

\bigskip

We would like to thank Stefan Ziegenbalg
for making its data publicly available and for his helpful comments, and Pascal Le D\^u for
maintaining the registry of amateur planetary nebula discoveries.
We thank Howard E. Bond for his careful reading of the manuscript and
his helpful comments.
UBV observations were obtained at the MDM Observatory,
operated by Dartmouth College, Columbia University, Ohio State
University, Ohio University, and the University of Michigan.
This work has made use of data from the European Space Agency (ESA) mission
{\it Gaia} (\url{https://www.cosmos.esa.int/gaia}), processed by the {\it Gaia}
Data Processing and Analysis Consortium (DPAC,
\url{https://www.cosmos.esa.int/web/gaia/dpac/consortium}). Funding for the DPAC
has been provided by national institutions, in particular the institutions
participating in the {\it Gaia} Multilateral Agreement.
This research has made use of the SIMBAD database and the VizieR
catalogue access tool, CDS, Strasbourg, France.
This publication makes use of data products from the Wide-field Infrared
Survey Explorer, which is a joint project of the University of California,
Los Angeles, and the Jet Propulsion Laboratory/California Institute of
Technology, funded by the National Aeronautics and Space Administration.
The National Radio Astronomy Observatory is a facility of the National
Science Foundation operated under cooperative agreement by Associated
Universities, Inc.
AI-based tools (Anthropic's Claude) were used to assist with the data
analysis and the preparation of this manuscript, with all results and text
verified by the authors.

\facilities{MDM Observatory (2.4m Hiltner)}
\software{PixInsight, Photoshop}

\bibliographystyle{aa}
\bibliography{pirate}

\end{document}